\documentclass[11pt,a4paper]{article}
\usepackage[T1]{fontenc}
\usepackage[utf8]{inputenc}
\usepackage{lmodern}
\usepackage[margin=2.5cm]{geometry}
\usepackage{amsmath,amssymb}
\usepackage{graphicx}
\usepackage{booktabs}
\usepackage{xcolor}
\usepackage[font=small,labelfont=bf]{caption}
\usepackage[numbers,sort&compress]{natbib}
\usepackage{microtype}
\usepackage{xurl}

\usepackage{tikz}
\usetikzlibrary{positioning,arrows.meta,shapes.geometric}
\newcommand{\doi}[1]{\href{https://doi.org/#1}{doi:\nolinkurl{#1}}}
\usepackage[colorlinks=true,linkcolor=blue!50!black,citecolor=blue!50!black,urlcolor=blue!50!black]{hyperref}

\newcommand{\Kz}{\textsf{K0}}
\newcommand{\Ko}{\textsf{K1}}
\newcommand{\Kt}{\textsf{K2}}
\newcommand{\Kta}{\textsf{K2a}}
\newcommand{\Ktb}{\textsf{K2b}}
\newcommand{\Kth}{\textsf{K3}}

\title{Slice-aware topological priors for myocardium segmentation in cardiac MRI: a base-to-apex evaluation}
\author{Ey\"up Yal\c{c}\i nkaya\\ \small The Scientific and Technological Research Council of T\"urkiye (T\"UB\.ITAK), Ankara, T\"urkiye\\ \small\href{mailto:eyup.yalcinkaya@tubitak.gov.tr}{eyup.yalcinkaya@tubitak.gov.tr}}
\date{December 2026}

\begin{document}
\maketitle

\begin{abstract}
Topological priors for myocardium segmentation assume that every short-axis slice shows one ring (Betti numbers $\beta_0=1$, $\beta_1=1$), yet published evaluations use only mid-ventricular slices or specify the topology of each slice by hand. We evaluate it on the full ACDC short-axis stack. Expert masks violate the ring assumption in about one slice in fifteen: empty slices beyond the ventricle, open basal rings, and apical solid disks, which cluster in hypertrophic cardiomyopathy (HCM; 17 of 30 HCM patients versus 10 of 120 others, odds ratio 14.4). We applied persistent-homology test-time refinement with fixed published settings to a U-Net baseline under four conditions: no prior, a uniform ring prior, a selective prior that skips slices by two mask-free rules, and an oracle prior from the expert mask. The analysis plan was fixed before testing. On the test set (1076 slices, 50 patients), the uniform prior repaired 21 slices but broke 46 (net $-25$; McNemar $p=0.003$): it created false myocardium on 43 of 47 correctly empty slices and opened false cavities in 3 apical HCM slices. The selective prior repaired 10 slices and broke none ($p=0.002$ versus baseline; $p<10^{-5}$ versus uniform). The oracle repaired 33 and broke none, so the harm lies in the prior, not in the loss. Myocardium Dice changed by less than 0.0003 and did not detect the harm; per-slice Betti accuracy did. Two further training seeds agreed. Topological priors should be applied per slice and evaluated on the whole stack with topology-aware metrics.

\end{abstract}

\section{Introduction}
Deep segmentation networks reach high Dice on cardiac MRI, yet their outputs can be anatomically impossible: a myocardium broken into pieces, or a ring with an extra hole. Topological losses built on persistent homology target exactly these errors. They penalise the network when the Betti numbers of its prediction differ from a prior, for the myocardium one connected ring ($\beta_0=1$, $\beta_1=1$) \citep{clough2022,byrne2022}.

The ring prior is true for mid-ventricular slices. It is not true for the whole heart. Beyond the apex and base the myocardium is absent. At the apex the cavity closes and the myocardium becomes a solid disk. At the base the ring opens toward the outflow tract. Earlier work handled this variation in two ways. Clough et al.\ specified the prior of every test slice in ACDC by manual inspection \citep{clough2022}; Byrne et al.\ restricted evaluation to three mid-ventricular slices per volume and noted that a slice-wise specification could be applied to apical and basal slices as well \citep{byrne2022,byrne2020}. Neither measured how often the ring prior is wrong, or what a uniform prior does where it is wrong. A clinical pipeline, however, segments the full stack, and volumes, masses and wall thickness are computed from all slices.

This paper asks what happens when the uniform ring prior is applied to every slice: how often it is wrong, what it does to the segmentation where it is wrong, and for which patients. We also ask whether a selective prior, which decides per slice without the expert mask, avoids the harm while keeping the benefit. Our contributions are:
\begin{enumerate}
\item \textbf{A census of ground-truth topology over the full ACDC stack.} We count how often expert masks violate the ring prior, by slice position, cardiac phase and diagnosis, and show that apical solid-disk slices are concentrated in HCM.
\item \textbf{Two distinct failure modes of the uniform prior.} On empty slices it creates false myocardium; on apical Type~A slices it opens a false cavity. We explain both from the form of the loss.
\item \textbf{A mask-free selective prior and its ablation.} Two simple rules, ``skip if the baseline predicts no myocardium'' and ``skip apical end-systolic slices'', each remove one failure mode; together they remove both.
\item \textbf{A metric finding.} Dice is blind to these topological failures, and boundary distance averaged over non-empty slices is confounded by which slices are non-empty; per-slice Betti accuracy exposes the failures directly.
\item \textbf{A pre-registered evaluation.} The analysis plan, thresholds and refinement settings were fixed on training and validation data before the test set was run once.
\end{enumerate}

\section{Related work}
\paragraph{Topological losses for segmentation.} Clough et al.\ introduced a differentiable loss on persistence barcodes that drives a prediction toward prescribed Betti numbers \citep{clough2022}. On ACDC they applied it as post-processing because myocardial topology varies along the stack, and specified the target topology of each test slice by manual inspection; this corresponds to our oracle condition. Byrne et al.\ extended the loss to multi-class priors and applied it as test-time refinement with an MSE term that keeps the output close to the original, evaluating on three mid-ventricular slices per volume \citep{byrne2022,byrne2020}. Hu et al.\ proposed a persistence-based loss that matches the diagram of the prediction to that of the ground truth \citep{hu2019}. Shit et al.\ (clDice) target the connectivity of tubular structures through skeletons \citep{shit2021}. Stucki et al.\ (Betti matching) match persistence pairs spatially between prediction and ground truth \citep{stucki2023}, and Berger et al.\ extended Betti matching to multi-class segmentation, including ACDC \citep{berger2024}. Wyburd et al.\ guarantee topology by deforming a binary prior with a learnt topology-preserving field, also on myocardium \citep{wyburd2024}; this enforces the prior's topology everywhere, the same assumption we examine here.

\paragraph{Evaluation of topology-aware segmentation.} Berger et al.\ showed that benchmarks of topology-aware methods are distorted by connectivity choices, by topological artifacts in the ground truth and by poorly matched metrics \citep{berger2025}. Our study adds two cardiac-specific points: the ground truth itself departs from the ring prior on about one slice in fifteen, and boundary distances averaged over non-empty slices change with the set of slices that a prior makes non-empty.

\paragraph{Where our work differs.} Losses that compare against the ground-truth diagram \citep{hu2019,stucki2023} need the mask and so act only in training. Prior-based losses \citep{clough2022,byrne2022} need only target Betti numbers and can act at test time, which is where a wrong prior can do harm. To our knowledge, no study has measured how often the cardiac ring prior is wrong over the full stack, what a uniform prior does on those slices, or whether a mask-free rule can decide per slice when to apply it.

\paragraph{Cardiac segmentation benchmarks.} ACDC \citep{bernard2018} is the standard benchmark for cine short-axis segmentation, with five diagnostic groups. Strong baselines such as nnU-Net \citep{isensee2021} reach high Dice, and the remaining errors concentrate at apical and basal slices, which are also the slices where anatomy departs from the ring.

\paragraph{Persistent homology on images.} We use cubical complexes and sublevel filtrations of the predicted probability \citep{wagner2012,edelsbrunner2010}, computed with GUDHI \citep{gudhi}. Persistence of sublevel sets is the discrete analogue of Morse theory \citep{forman1998}: bars are born and die at critical cells. Section~\ref{sec:background} uses this view to explain where the loss acts.

\section{Background: cubical persistent homology and Morse theory}\label{sec:background}
This section collects the topology the rest of the paper uses: Betti numbers of a binary mask, the cubical complex of an image, persistence barcodes, the loss built on them, and a Morse-theoretic reading of where that loss acts.

\subsection{Betti numbers of a binary mask}
For a binary mask $M\subset\Omega$, the Betti number $\beta_0$ counts connected components and $\beta_1$ counts holes, that is, bounded components of the background. A myocardial ring has $(\beta_0,\beta_1)=(1,1)$, a solid disk $(1,0)$, an open ring also $(1,0)$, and an empty mask $(0,0)$. On a pixel grid, ``connected'' needs a choice of neighbourhood. We use 8-connectivity for the foreground and 4-connectivity for the background. This pairing is the standard one in digital topology \citep{kong1989}: with it, a closed digital curve separates the plane into exactly one inside and one outside, as the Jordan curve theorem requires, and $\beta_0-\beta_1$ equals the Euler characteristic $\chi=V-E+F$ of the mask's cubical complex. With the same connectivity for both, this fails: under 4-connectivity a diagonal closed curve of pixels is not connected yet still encloses a region, and under 8-connectivity it is connected but encloses nothing.

\subsection{Cubical complexes and sublevel filtrations}
An image is naturally a cubical complex \citep{kaczynski2004}. Its elementary cubes are products of intervals $[z,z+1]$ or points $[z,z]$ with $z\in\mathbb{Z}$; a pixel is a 2-cube, its sides are 1-cubes and its corners 0-cubes. Let $p:\Omega\to[0,1]$ be the predicted myocardium probability on the $H\times W$ grid. We assign each pixel the value $f=1-p$ and each lower-dimensional face the minimum value of the pixels that contain it. The sublevel sets
\begin{equation}
X_t=\{x\in\Omega : f(x)\le t\},\qquad t\in[0,1],
\end{equation}
are then unions of closed pixels. Two pixels that share only a corner are joined in $X_t$, so the foreground of $X_t$ is 8-connected and its background 4-connected, which matches the convention above. As $t$ grows, $X_t$ grows from the most confident myocardium pixels to the whole image: a nested family called a filtration.

\subsection{Persistence barcodes}
Along the filtration, components and holes appear and disappear. Homology over $\mathbb{F}_2$ records each of them as a bar $[b,d)$: the feature is born at $t=b$ and dies at $t=d$, when a component merges into an older one or a hole is filled. Its length $\ell=d-b$ is its persistence. The essential $H_0$ bar, the first component, never dies and is closed at $d=1$. The barcode encodes the Betti numbers at every threshold at once: $\beta_k(X_t)$ is the number of dimension-$k$ bars that contain $t$. Long bars describe structure that survives a wide range of thresholds; short bars describe noise. The barcode is also stable: by the stability theorem \citep{cohensteiner2007}, the bottleneck distance between the barcodes of two functions is at most $\|f-g\|_\infty$, so a small change in the probability map moves the barcode only a little.

\begin{figure}[!htbp]
\centering
\includegraphics[width=0.92\linewidth]{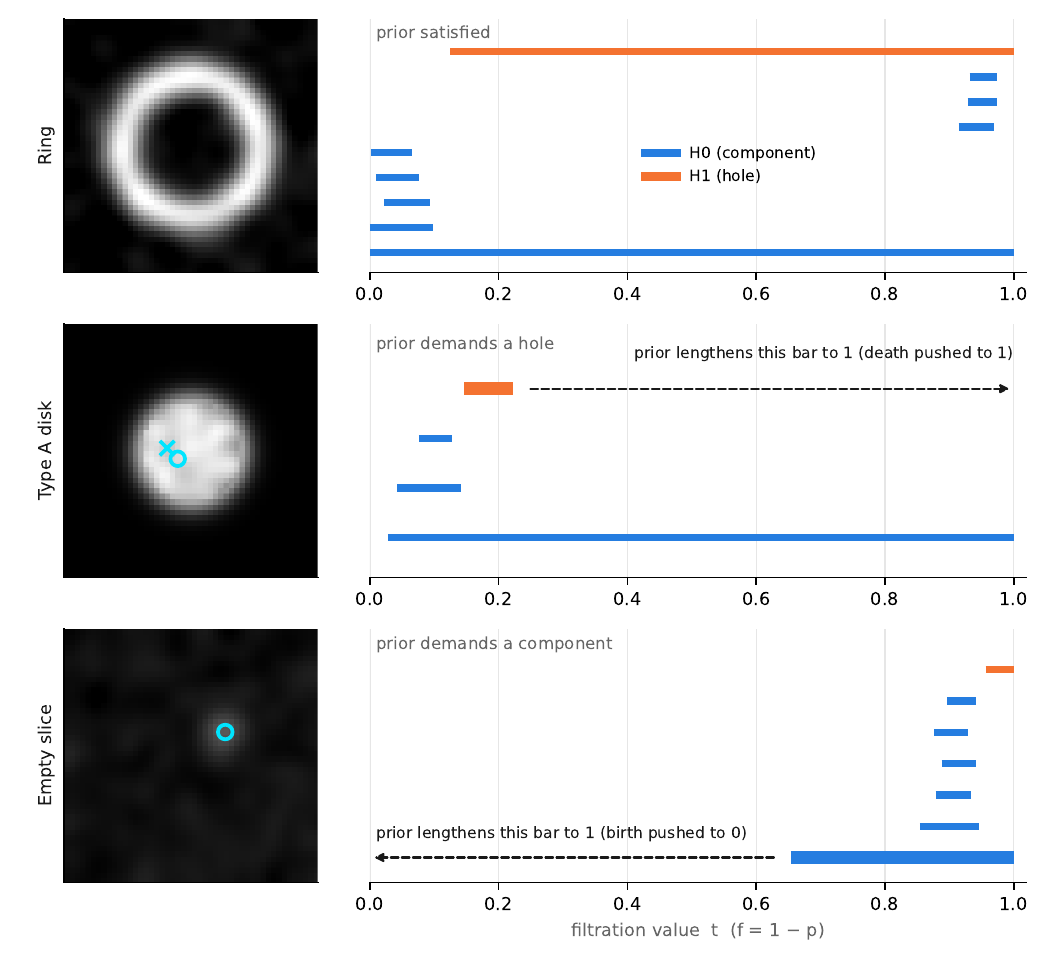}
\caption{Persistence barcodes of three synthetic probability maps (left, white $=$ high $p$). Blue: $H_0$ bars (components); orange: $H_1$ bars (holes); only bars longer than 0.04 are shown. Top: a ring satisfies the prior $\beta^*=(1,1)$. Middle: for a solid disk the prior must lengthen the longest $H_1$ bar, a noise bar, by pushing its death towards 1; the circle and cross mark its birth and death pixels, where the gradient acts and a false cavity opens. Bottom: for an empty slice the prior must lengthen the essential $H_0$ bar by pushing its birth towards 0, i.e.\ raising $p$ at the circled pixel, which grows false myocardium.}\label{fig:barcode}
\end{figure}

Figure~\ref{fig:barcode} shows barcodes for three typical probability maps. A ring has one long $H_0$ bar and one long $H_1$ bar, so its barcode already agrees with the ring prior. A solid disk has one long $H_0$ bar and only short $H_1$ bars, created by noise inside the disk. An empty slice has only short bars; even its essential $H_0$ bar is short, because it is born late, at $t=1-\max p$.

\subsection{The topological loss}
Sort the bars of dimension $k$ by length, $\ell_{k,1}\ge\ell_{k,2}\ge\dots$ For target Betti numbers $\beta^*=(\beta^*_0,\beta^*_1)$ the loss of Clough et al.\ \citep{clough2022} is
\begin{equation}\label{eq:topo}
L_{\mathrm{topo}}=\sum_{k\in\{0,1\}}\Big[\sum_{i\le\beta^*_k}\big(1-\ell_{k,i}^2\big)+\sum_{i>\beta^*_k}\ell_{k,i}^2\Big].
\end{equation}
The first sum lengthens the $\beta^*_k$ longest bars toward full persistence; the second shrinks all others toward zero.

\subsection{A Morse-theoretic reading}
\paragraph{Where the gradient goes.} Each bar length is a difference of two pixel values, $\ell=f(\sigma_d)-f(\sigma_b)$, where $\sigma_b$ and $\sigma_d$ are the critical cells at which the feature is born and dies. The loss is therefore piecewise smooth in $p$, and its gradient is non-zero only at critical cells: two pixels per bar. This is the discrete counterpart of Morse theory, in which the topology of sublevel sets changes only at critical points of $f$. Refinement moves the values of a few critical pixels at a time; the MSE term spreads the change to their neighbours.

\paragraph{Two predictable failure modes.} The Morse reading explains what a wrong prior does (Figure~\ref{fig:barcode}, middle and bottom).
\begin{itemize}
\item \emph{Empty slice, $\beta^*_0=1$.} The essential $H_0$ bar is born at the minimum of $f$, so $\ell=\max p$. The term $1-\ell^2$ pushes the single most confident pixel toward $p=1$, and the refinement grows a false myocardium blob around it.
\item \emph{Apical solid disk, $\beta^*_1=1$.} A solid disk has no $H_1$ bar of meaningful length. The loss lengthens the longest small $H_1$ bar by lowering $p$ at its death cell, a pixel inside the disk, and so opens a false cavity.
\end{itemize}
In both cases the gradient is concentrated, so the damage is small in area. This is why Dice barely changes while boundary distance and topology do (Section~\ref{sec:results}).

\section{Methods}
\paragraph{Baseline network.} A 2D U-Net \citep{ronneberger2015} with four resolution levels, 16 base filters and four output classes (background, RV, myocardium, LV cavity), 1.94\,M parameters. It is trained on $160\times160$ slices with cross-entropy plus soft Dice (foreground classes only), Adam (learning rate $10^{-3}$, weight decay $10^{-5}$), cosine schedule, 120 epochs, random $90^\circ$ rotations, flips and intensity jitter. The checkpoint with the best validation myocardium Dice is kept. The baseline is deliberately standard: the question is what the prior does, not how far the backbone can be pushed.

\paragraph{Test-time refinement.} Following Byrne et al.\ \citep{byrne2022}, each test slice is refined separately. A copy of the trained network is updated to minimise
\begin{equation}
L=L_{\mathrm{topo}}(p;\beta^*)+\lambda\,\frac{1}{|\Omega|}\sum_{x\in\Omega}\big(p(x)-p_0(x)\big)^2,
\end{equation}
where $p_0$ is the baseline myocardium probability. We use the published settings without tuning: $\lambda=1000$, Adam with learning rate $10^{-5}$, 100 steps, batch normalisation in evaluation mode. Persistence is computed with GUDHI on $f=1-p$; we verified the pixel indexing of critical cells (column-major in GUDHI) and the gradient against finite differences.

\paragraph{Topology of a prediction.} The label map is the argmax over classes. The myocardium Betti numbers are computed with 8-connectivity for the foreground and 4-connectivity for the background, so that the two are dual. A slice is topologically correct when $(\beta_0,\beta_1)$ of the prediction equals that of the expert mask after the same preprocessing.

\begin{figure}[!htbp]
\centering
\begin{tikzpicture}[node distance=5mm and 5mm,
  box/.style={draw,rounded corners,align=center,font=\small,minimum height=10mm,inner sep=4pt},
  dec/.style={draw,diamond,aspect=2.2,align=center,font=\small,inner sep=1pt},
  arr/.style={-{Stealth[length=2mm]},thick}]
\node[box] (img) {Short-axis\\slice};
\node[box,right=of img] (unet) {Baseline\\U-Net $\to p_0$};
\node[dec,right=of unet] (dec) {Prior\\$\beta^*$?};
\node[box,right=10mm of dec] (ph) {Persistence\\of $f=1-p$};
\node[box,right=of ph] (ref) {Refine 100 steps\\$L_{\rm topo}+\lambda\,\mathrm{MSE}$};
\node[box,below=12mm of dec] (skip) {Keep $p_0$};
\node[box,below=12mm of ref] (out) {Prediction\\Betti check};
\draw[arr] (img)--(unet); \draw[arr] (unet)--(dec);
\draw[arr] (dec)--node[above,font=\scriptsize]{refine}(ph); \draw[arr] (ph)--(ref);
\draw[arr] (dec)--node[left,font=\scriptsize,align=right]{\Kz, or skip\\rule in \Kt}(skip);
\draw[arr] (ref)--(out); \draw[arr] (skip)--(out);
\draw[arr,dashed] (ref.north) to[bend right=25] node[above,font=\scriptsize]{update $p$} (ph.north);
\end{tikzpicture}
\caption{Pipeline. \Ko{} sends every slice to refinement with $\beta^*=(1,1)$; \Kt{} skips slices by two mask-free rules; \Kth{} takes $\beta^*$ from the expert mask.}\label{fig:pipeline}
\end{figure}
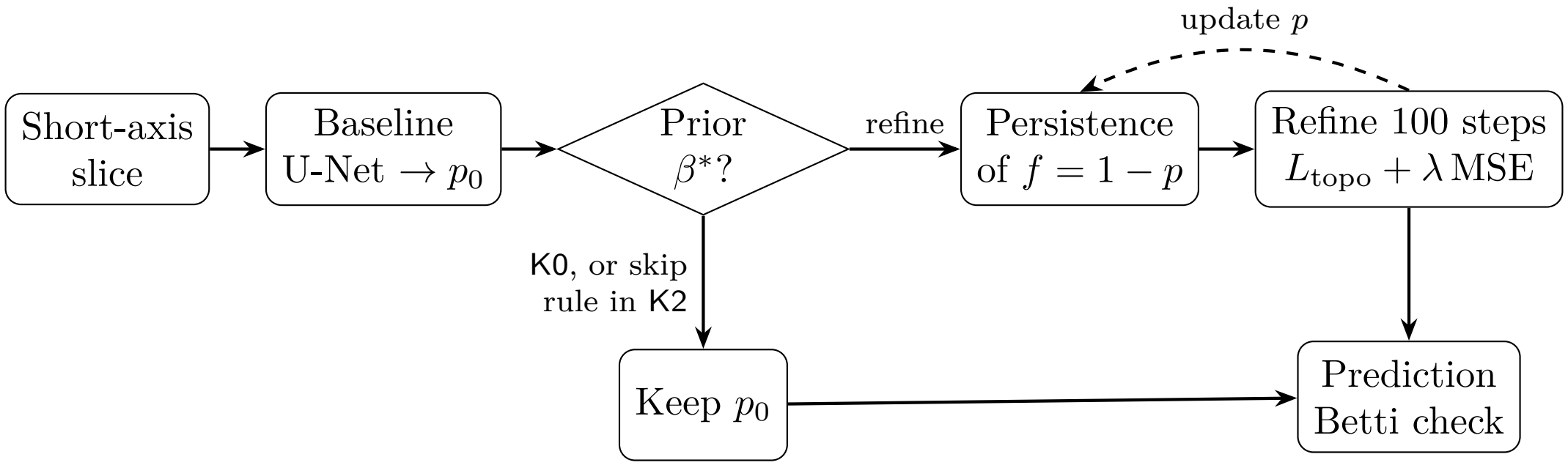

\paragraph{Conditions.} All conditions start from the same baseline prediction (Table~\ref{tab:conditions}, Figure~\ref{fig:pipeline}). Relative position runs from 0 at the most basal slice to 1 at the most apical. The threshold $t=0.75$ was chosen on the training split only: it skips 15 of 16 Type~A slices there, at the cost of skipping 188 of 1468 ring slices. A second threshold, $t=0.90$, is a pre-registered sensitivity analysis. \Kth{} is an upper bound, not a usable method: it shows what refinement could do with a perfect per-slice prior.

\begin{table}[!htbp]
\centering\small
\caption{Refinement conditions. All start from the same baseline prediction.}\label{tab:conditions}
\begin{tabular}{@{}llp{6.6cm}l@{}}
\toprule
Condition & Prior $\beta^*$ & Slices refined & Needs mask\\
\midrule
\Kz{} baseline & none & none & no\\
\Ko{} uniform & $(1,1)$ & all & no\\
\Kt{} selective & $(1,1)$ & all except: baseline predicts no myocardium, or end-systolic and relative position $\ge t$ & no\\
\Kta{} ablation & $(1,1)$ & all except: baseline predicts no myocardium & no\\
\Ktb{} ablation & $(1,1)$ & all except: end-systolic and relative position $\ge t$ & no\\
\Kth{} oracle & expert mask & all & yes\\
\bottomrule
\end{tabular}
\end{table}

\section{Data: ACDC and the topology of expert masks across the stack}
About one slice in fifteen of the full ACDC stack (200 of 2978) violates the ring prior in its expert mask, and the solid apical disk is largely an HCM phenomenon.

\paragraph{Dataset.} ACDC \citep{bernard2018} contains cine short-axis MRI of 150 patients in five equal groups: dilated cardiomyopathy, HCM, previous myocardial infarction, normal, and abnormal right ventricle. Expert labels for RV, myocardium and LV cavity are given at end-diastole (ED) and end-systole (ES). We use the 100 training patients for training and validation (80/20 split stratified by group and by presence of a Type~A slice, seed 42) and the 50 test patients only for the final evaluation. All volumes are resampled to 1.5\,mm in-plane, centre-cropped to $160\times160$ and normalised per volume to the 1st--99th intensity percentiles. Target Betti numbers are always computed from the preprocessed mask.

\begin{figure}[!htbp]
\centering
\includegraphics[width=\linewidth]{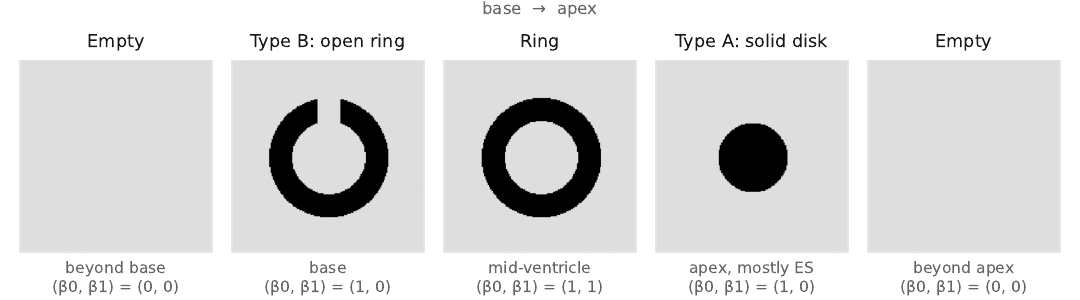}
\caption{Myocardium topology along the short-axis stack (schematic). Only mid-ventricular slices satisfy the ring prior $(\beta_0,\beta_1)=(1,1)$.}\label{fig:types}
\end{figure}

\paragraph{Slice types.} Every slice is classified by the Betti numbers of its expert myocardium mask (Table~\ref{tab:types}, Figure~\ref{fig:types}). No other topology occurs. Type~B is ambiguous: six of seven Type~B slices become rings after one to four steps of morphological closing, so they reflect a gap in the annotation as much as the anatomy. Type~A is unambiguous: the LV cavity is absent and the myocardium is a filled region.

\begin{table}[!htbp]
\centering\small
\caption{Topology of expert myocardium masks over the full stack.}\label{tab:types}
\begin{tabular}{@{}lcrrl@{}}
\toprule
Slice type & $(\beta_0,\beta_1)$ & Training & Test & Where it occurs\\
\midrule
Ring & $(1,1)$ & 1801 & 977 & mid-ventricle\\
Empty & $(0,0)$ & 74 & 87 & beyond apex or base\\
Type A, solid disk & $(1,0)$ & 20 & 12 & apex (rel.\ position $\ge0.78$), mostly ES\\
Type B, open ring & $(1,0)$ & 7 & 0 & base (rel.\ position $\le0.06$)\\
\midrule
Total & & 1902 & 1076 & \\
\bottomrule
\end{tabular}
\end{table}

\paragraph{Type A and HCM.} Type~A slices arise when the cavity is obliterated at the apex in systole, which thick walls make more likely (Table~\ref{tab:hcm}). The association is strong in the combined data (Fisher exact test, odds ratio 14.4, $p\approx3\times10^{-8}$) and in the same direction in the test set alone ($p\approx0.065$). A uniform ring prior therefore does not fail at random: it fails most often in the patients whose wall thickness is the clinical question.

\begin{table}[!htbp]
\centering\small
\caption{Patients with at least one Type~A slice.}\label{tab:hcm}
\begin{tabular}{@{}lcc@{}}
\toprule
 & HCM & Other groups\\
\midrule
Training & 13/20 & 5/80\\
Test & 4/10 & 5/40\\
Combined & 17/30 & 10/120\\
\bottomrule
\end{tabular}
\end{table}

\section{Experimental protocol and pre-registered analysis plan}
The analysis plan was fixed on 11 December 2026, after the validation experiments and before any test-set refinement was run. The test set was then run once per condition, with no change of settings after results were seen.

\paragraph{Fixed choices.} Baseline checkpoint (seed 0); refinement settings of Byrne et al.\ ($\lambda=1000$, learning rate $10^{-5}$, 100 steps, Clough loss) with no tuning; \Kt{} threshold $t=0.75$ from the training split, with $t=0.90$ as sensitivity analysis.

\paragraph{Primary endpoint.} Per-slice topological correctness. Paired comparisons \Ko{} vs \Kz, \Kt{} vs \Kz{} and \Kt{} vs \Ko{} with the exact McNemar test, overall and by slice type. We report the numbers of slices fixed and broken relative to the baseline, and Holm-adjusted $p$-values for the three primary comparisons.

\paragraph{Secondary endpoints.}
\begin{itemize}
\item Per-volume Dice for myocardium, LV and RV; paired Wilcoxon signed-rank test.
\item Per-slice 95th-percentile Hausdorff distance (HD95) of the myocardium in mm, on slices where both prediction and mask are non-empty. Because refinement can create myocardium on a slice where the baseline had none, the set of such slices differs between conditions; we therefore compare HD95 on the common set of slices where it is defined under every condition (paired Wilcoxon test).
\item On empty slices, where HD95 is undefined: the number of slices with any false myocardium and its mean area (1 pixel $=2.25$\,mm$^2$).
\end{itemize}

\paragraph{Subgroups and robustness.} Slice type (ring, Type~A, Type~B, empty) and diagnostic group, with HCM as the group of interest. The baseline is retrained with seeds 1 and 2 and at least \Kz, \Ko{} and \Kt{} are repeated.

\paragraph{Compute.} All experiments ran on a laptop CPU (Intel 11th generation, 8 threads, 16\,GB RAM, no GPU). Baseline training takes about 2.2\,min per epoch; refinement takes about 20\,s per slice. Code and per-slice results are available at \url{https://github.com/EyupY2022/slice-aware-topological-priors}.

\section{Results}\label{sec:results}
On the pre-registered test set, the uniform prior made more slices wrong than right (net $-25$), the selective prior broke none (net $+10$), and Dice saw neither effect; validation showed the same pattern (net $-10$ and $+2$).

\subsection{Baseline}
The seed-0 baseline reached validation Dice of 0.888 (myocardium), about 0.94 (LV) and about 0.915 (RV); 96.3\% of validation slices had correct myocardium topology. On the test set it reached mean volume Dice of 0.896 (myocardium), 0.938 (LV) and 0.897 (RV), with correct myocardium topology in 91.9\% of slices: 95.7\% of rings, 58.3\% of Type~A slices and 54.0\% of empty slices.

\subsection{Validation (354 slices, 20 patients; exploratory)}
Table~\ref{tab:val} summarises the validation results.

\begin{table}[!htbp]
\centering\small
\caption{Validation: fraction of slices with correct myocardium topology (top) and change versus the baseline in number of slices (bottom).}\label{tab:val}
\begin{tabular}{@{}lrcccccc@{}}
\toprule
 & $n$ & \Kz & \Ko & \Kt & \Kta & \Ktb & \Kth\\
\midrule
Ring & 332 & 0.976 & 0.988 & 0.982 & 0.988 & 0.982 & 0.988\\
Type A & 4 & 1.000 & 0.500 & 1.000 & 0.500 & 1.000 & 1.000\\
Type B & 1 & 0 & 0 & 0 & 0 & 0 & 1\\
Empty & 17 & 0.765 & 0.059 & 0.765 & 0.765 & 0.412 & 0.824\\
All & 354 & 0.963 & 0.935 & 0.969 & 0.969 & 0.952 & 0.980\\
\midrule
Rings fixed & & -- & 4 & 2 & 4 & 2 & 4\\
Type A broken & & -- & 2 & 0 & 2 & 0 & 0\\
Empty broken & & -- & 12 & 0 & 0 & 6 & 0\\
Net & & -- & $-10$ & $+2$ & $+2$ & $-4$ & $+6$\\
\bottomrule
\end{tabular}
\end{table}

\paragraph{Uniform prior.} \Ko{} fixed 4 rings but broke 14 slices (exact McNemar, 4 vs 14, $p=0.031$; Holm-adjusted $p\approx0.062$). The damage came from both failure modes predicted in Section~\ref{sec:background}. Twelve of 17 empty slices received false myocardium ($p=0.0005$). Two of four Type~A slices received a false cavity; both are ES apical slices of HCM patients.

\paragraph{Selective prior.} \Kt{} broke no slice and fixed 2 rings (vs \Kz, $p=0.50$; vs \Ko, 14 vs 2, $p=0.004$, Holm-adjusted $p\approx0.013$). The ablation separates the two rules. ``Skip if no myocardium'' (\Kta) removed all damage on empty slices but none on Type~A. ``Skip apical ES'' (\Ktb) protected all Type~A slices but left half the empty-slice damage (6 broken, $p=0.031$). Only the combination removed both.

\paragraph{Dice and HD95 (validation).} All paired differences in volume Dice were at most 0.0003. On Type~A slices, myocardium HD95 rose from 4.41\,mm (\Kz) to 9.57\,mm (\Ko) and stayed at 4.41\,mm under \Kt, \Ktb{} and \Kth; on ring slices it was 2.73--2.78\,mm in all conditions.

\paragraph{False myocardium on empty slices.} The baseline produced false myocardium on 4 of 17 empty slices, each large (about 470\,mm$^2$). \Ko{} added false myocardium on 12 more, each small (about 40\,mm$^2$), consistent with a blob grown around one critical pixel. Counts with any false myocardium: \Kz{} 4, \Ko{} 16, \Kt{} 4, \Kta{} 4, \Ktb{} 10, \Kth{} 3.

\begin{figure}[!htbp]
\centering
\includegraphics[width=\linewidth]{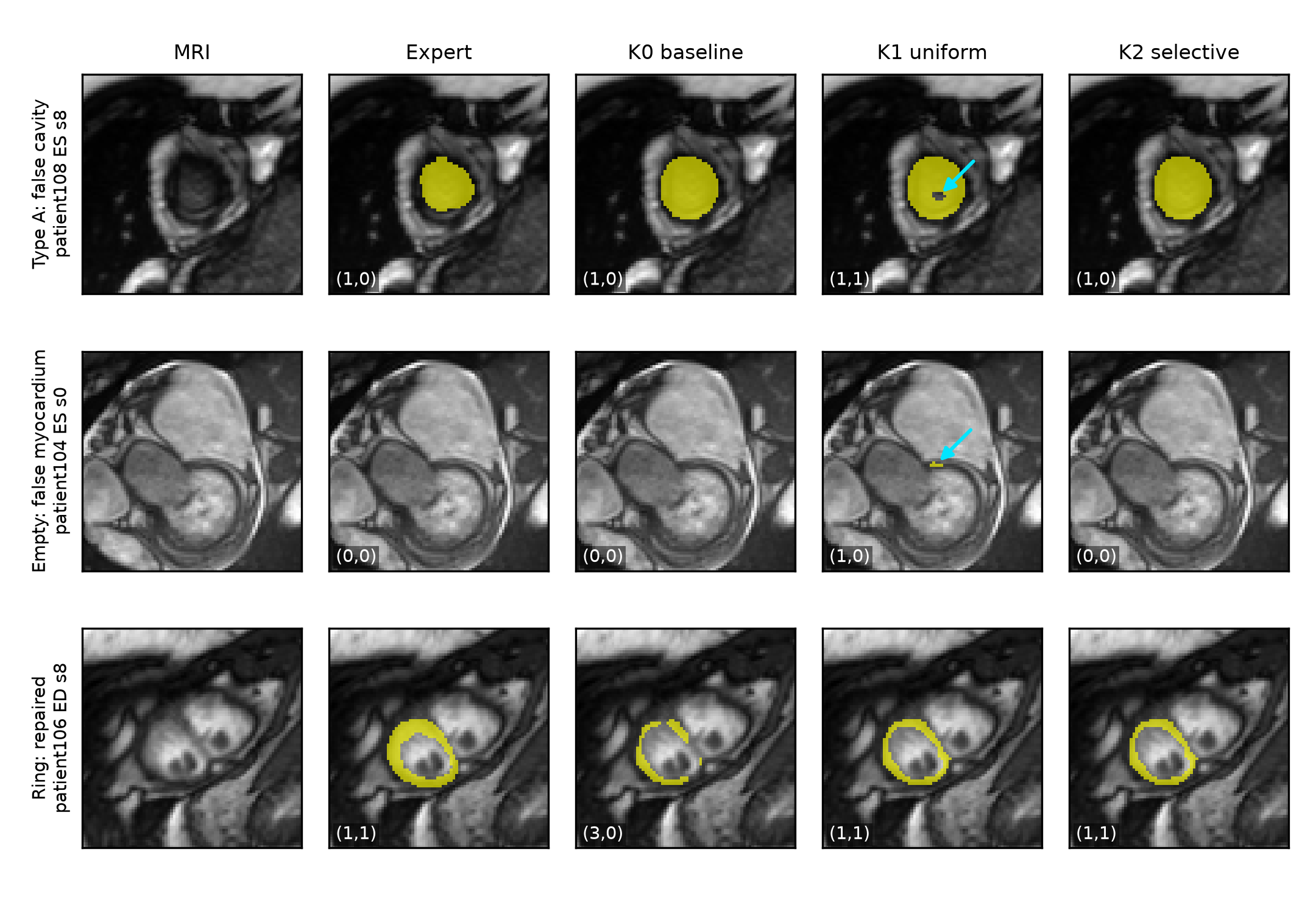}
\caption{Test-set examples, seed 0 (yellow: myocardium; corner labels give $(\beta_0,\beta_1)$). Top: end-systolic apical slice of an HCM patient (patient 108, Type~A); the uniform prior \Ko{} opens a false cavity, the selective prior \Kt{} skips the slice. Middle: basal slice with no myocardium (patient 104); \Ko{} grows a small false blob. Arrows mark the false cavity and the false blob. Bottom: a ring that the baseline breaks into three pieces (patient 106), joined into one ring by both priors.}\label{fig:examples}
\end{figure}

\subsection{Test (1076 slices, 50 patients; pre-registered)}
Table~\ref{tab:test} gives the primary endpoint. Holm adjustment over the three primary comparisons leaves all three significant (adjusted $p=0.004$ for \Ko{} vs \Kz{} and for \Kt{} vs \Kz; $p<10^{-4}$ for \Kt{} vs \Ko).

\begin{table}[!htbp]
\centering\small
\caption{Test set (pre-registered; 1076 slices, 50 patients). Top: fraction of slices with correct myocardium topology. Bottom: slices fixed and broken relative to the baseline, and exact McNemar $p$ against \Kz.}\label{tab:test}
\begin{tabular}{@{}lrccc@{}}
\toprule
 & $n$ & \Kz & \Ko & \Kt\\
\midrule
Ring & 977 & 0.957 & 0.975 & 0.967\\
Type A & 12 & 0.583 & 0.583 & 0.583\\
Empty & 87 & 0.540 & 0.046 & 0.540\\
All & 1076 & 0.919 & 0.896 & 0.928\\
\midrule
Rings fixed & & -- & 18 & 10\\
Type A fixed & & -- & 3 & 0\\
Type A broken & & -- & 3 & 0\\
Empty broken & & -- & 43 & 0\\
Net & & -- & $-25$ & $+10$\\
McNemar $p$ vs \Kz & & -- & 0.003 & 0.002\\
\bottomrule
\end{tabular}
\end{table}

\paragraph{Uniform prior.} \Ko{} repaired 18 rings ($p<10^{-5}$) but put false myocardium on 43 of the 47 empty slices that the baseline had segmented correctly ($p<10^{-12}$). On empty slices, the number with any false myocardium rose from 40 of 87 (\Kz) to 83 of 87. Among Type~A slices, \Ko{} opened a false cavity in 3, all end-systolic apical slices of HCM patients (patients 108, 138 and 142; Figure~\ref{fig:examples}, top). It also ``repaired'' 3 Type~A slices, but only by accident: in each, the baseline had predicted no myocardium at all, the $\beta_0$ term created a component and the $\beta_1$ term failed to open a hole, leaving the correct $(1,0)$. These are the empty-slice failure mode landing on the right answer, not evidence that the ring prior suits the apex.

\paragraph{Selective prior.} \Kt{} repaired 10 rings and broke no slice. The cost of selectivity is visible against \Ko: 8 rings that \Ko{} repaired were skipped by \Kt{} ($p=0.008$), and the 3 accidental Type~A repairs were not made. Against this, \Kt{} avoided all 46 slices broken by \Ko{} (46 vs 11 discordant slices, $p<10^{-5}$).

\paragraph{Dice and HD95.} Mean myocardium Dice was 0.8958 (\Kz), 0.8956 (\Ko) and 0.8958 (\Kt). The difference \Ko{} $-$ \Kz{} was not significant (Wilcoxon $p=0.074$) and was largest in the RV and HCM groups ($-0.0007$ and $-0.0005$). \Kt{} was higher than \Ko{} by $0.0003$ ($p=0.0007$), statistically detectable but far too small to matter clinically.

Raw HD95 averages are misleading here. Under \Ko{} and \Kth, refinement created myocardium on 10 ring and 3 Type~A slices where the baseline had predicted none; these difficult slices then enter the HD95 average for those conditions only, and raised the raw ring mean from 2.73\,mm (\Kz) to 2.99\,mm. On the 975 slices where HD95 is defined under every condition, refinement towards a ring improved ring boundaries slightly (2.73\,mm for \Kz, 2.60\,mm for \Ko{} and \Kth, 2.69\,mm for \Kt; \Ko{} and \Kth{} vs \Kz{} $p=0.005$). On the 9 common Type~A slices, mean HD95 was 6.76\,mm for \Kz, 8.46\,mm for \Ko, 6.67\,mm for \Kt{} and 6.29\,mm for \Kth. The increase under \Ko{} comes from the three slices with a false cavity and is not significant with 9 slices ($p=0.44$). Boundary distance therefore does register the false cavities, but too weakly to serve as the primary measure; the per-slice topology check does.

\paragraph{Size of the false myocardium.} The 43 blobs that \Ko{} created on clean empty slices were small: mean area 23\,mm$^2$, median 22\,mm$^2$, about ten pixels. This matches the mechanism of Section~\ref{sec:background}: the loss raises one critical pixel and the refinement grows a small component around it. The baseline's own false myocardium on empty slices was much larger (mean 528\,mm$^2$ on 40 slices). The oracle target $\beta^*=(0,0)$ removed it from 10 slices, but the remaining 30 were large (mean 672\,mm$^2$): a large false region has a long $H_0$ bar, and the MSE term resists the large change needed to remove it.

\paragraph{Oracle prior: the harm comes from the prior, not the loss.} With the expert topology as target, \Kth{} repaired 33 slices and broke none (vs \Kz{} $p<10^{-9}$): 18 rings, 10 empty slices and 5 Type~A slices. The same loss, given $\beta^*=(0,0)$, removed false myocardium from 10 empty slices; given $\beta^*=(1,0)$, it closed the false cavity that the baseline itself had produced in two apical slices (patients 110 and 146) and grew the missing myocardium in three others. Topology was correct in 95.0\% of slices, against 92.8\% for \Kt{} and 89.6\% for \Ko, and myocardium Dice rose by $0.0007$ ($p<10^{-4}$), with the largest gains in the RV and NOR groups. The refinement mechanism is therefore sound; what fails under \Ko{} is the assumption that every slice is a ring. The gap between \Kt{} and \Kth{} (23 vs 0 discordant slices, $p<10^{-6}$: 8 rings, 10 empty and 5 Type~A slices) is the headroom left for a better per-slice prior.

\paragraph{Sensitivity to the threshold.} Raising the apical threshold to $t=0.90$ refined 93 more slices than $t=0.75$. It repaired 3 more rings (13 vs 10) but opened a false cavity in one Type~A slice, again an end-systolic apical slice of an HCM patient (patient 108), which $t=0.75$ had protected. The two thresholds did not differ significantly (3 vs 1 discordant slices, $p=0.63$), and both kept all empty slices intact. The choice of $t$ trades a few ring repairs against the safety of HCM apical slices, and the cost of a wrong choice falls on the same patient group.

\begin{figure}[!htbp]
\centering
\includegraphics[width=\linewidth]{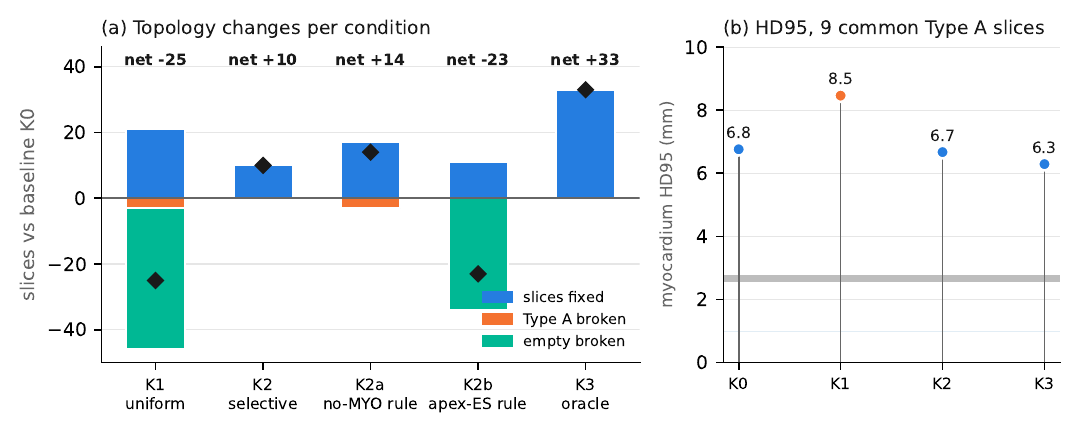}
\caption{Test set (seed 0). (a) Slices repaired (up) and broken (down) relative to the baseline; labels and diamonds give the net change. \Kta{} and \Ktb{} each apply one of the two rules of \Kt. (b) Myocardium HD95 on the 9 Type~A slices where it is defined under every condition; the grey band marks ring slices (2.6--2.7\,mm).}\label{fig:val}
\end{figure}

\paragraph{Ablation: each rule removes one failure mode.} Figure~\ref{fig:val} shows the two rules of \Kt{} applied separately on the test set. ``Skip if no myocardium'' alone (\Kta) protected every empty slice but opened a false cavity in the same three HCM apical slices as \Ko{} (patients 108, 138 and 142); it repaired 17 rings, so its net change was $+14$ ($p=0.003$ vs \Kz). ``Skip apical end-systolic slices'' alone (\Ktb) protected every Type~A slice but corrupted 34 empty slices, a net change of $-23$ ($p<0.001$ vs \Kz). Only the combination removed both failure modes. Notably, \Kta{} has the highest overall topological accuracy of all mask-free conditions (93.2\%, vs 92.8\% for \Kt; $p=0.34$), because it refines 7 more rings. Its advantage is bought with the HCM apical slices: judged by the aggregate alone, the variant that harms the patients most at risk would look best. This is the case for reporting topology by slice type.

\subsection{Robustness across seeds}
The baseline was retrained with two further seeds (best validation myocardium Dice 0.883 and 0.888, against 0.888 for seed 0), and \Kz, \Ko{} and \Kt{} were repeated on the test set (Table~\ref{tab:seeds}). The pattern held in every seed. \Ko{} broke more slices than it repaired (net $-25$, $-21$, $-26$; McNemar $p=0.003$, $0.029$, $0.007$), almost entirely through false myocardium on empty slices: it corrupted 43 of 47, 52 of 53 and 53 of 54 empty slices that the baseline had right. \Kt{} repaired 10, 20 and 20 slices and broke 0, 0 and 1 ($p=0.002$, $2\times10^{-6}$, $2\times10^{-5}$), and beat \Ko{} in every seed ($p<10^{-5}$). The Dice difference \Ko{} $-$ \Kz{} was $-0.00019$ in all three seeds, never larger than two parts in ten thousand.

\begin{table}[!htbp]
\centering\small
\caption{Robustness across three baseline seeds (test set, 1076 slices). Slices repaired / broken relative to each seed's own baseline, net change, and exact McNemar $p$ against \Kz.}\label{tab:seeds}
\begin{tabular}{@{}lccccccc@{}}
\toprule
 & \multicolumn{3}{c}{\Ko{} uniform} & & \multicolumn{3}{c}{\Kt{} selective}\\
\cmidrule{2-4}\cmidrule{6-8}
Seed & repaired / broken & net & $p$ & & repaired / broken & net & $p$\\
\midrule
0 & 21 / 46 & $-25$ & 0.003 & & 10 / 0 & $+10$ & 0.002\\
1 & 32 / 53 & $-21$ & 0.029 & & 20 / 0 & $+20$ & $<10^{-5}$\\
2 & 30 / 56 & $-26$ & 0.007 & & 20 / 1 & $+19$ & $<10^{-4}$\\
\midrule
\multicolumn{8}{@{}l}{\footnotesize Empty slices broken by \Ko: 43/47, 52/53, 53/54 of those correct at baseline; by \Kt: 0 in all seeds.}\\
\bottomrule
\end{tabular}
\end{table}

On Type~A slices the picture varies with the baseline. Across the three seeds \Ko{} opened a false cavity in 7 Type~A slices: 4 from HCM patients, 2 from normal subjects and 1 from a DCM patient. It also repaired 10, in each case by merging a fragmented or missing apical myocardium into one component, the $\beta_0$ term acting correctly while the $\beta_1$ term failed to open a hole. \Kt{} broke one Type~A slice in total: an end-diastolic apical slice (patient 149, seed 2), which its end-systolic rule does not cover.

\section{Discussion}
A topological prior is only as good as its match to the anatomy of each slice. Evaluating it on mid-ventricular slices measures its benefit where it cannot be wrong; evaluating it on the full stack also measures its cost.

\paragraph{Why the harm is easy to miss.} Both failure modes are small in area because the gradient of a persistence loss lives on a few critical pixels. Dice, an area overlap averaged over the volume, hardly moves. Yet a false cavity in an apical HCM slice changes the apparent wall, and a false blob beyond the apex adds myocardium where there is none. Per-slice topology checks should be reported alongside Dice whenever topological priors are used; boundary distances help only if they are compared on a common set of slices, since a prior that creates or removes structure changes which slices enter the average.

\paragraph{Who pays.} Type~A slices are concentrated in HCM: 17 of 30 HCM patients have one, against 10 of 120 others. A uniform ring prior attacks every Type~A slice it refines, whatever the diagnosis; across three seeds, 4 of the 7 false cavities were in HCM patients. Because HCM patients carry most of the solid apical slices, they carry most of this risk, and they are the group in which apical wall thickness and mass matter most. An error that is rare overall can be common within one diagnosis.

\paragraph{What the selective prior does and does not do.} \Kt{} needs no expert mask and adds no parameters beyond one threshold set on training data. It removed both failure modes on validation and, apart from one end-diastolic apical slice, on the test set in all three seeds, at the price of skipping some ring slices that could have been improved (8 of 18 on the test set). The oracle \Kth{} shows the remaining headroom; closing it needs a per-slice prediction of the target Betti numbers rather than hand-written rules.

\paragraph{Limitations.}
\begin{itemize}
\item One dataset, 2D slices, one backbone, test-time refinement only; priors applied during training may behave differently.
\item Few Type~A slices (4 in validation, 12 in test), so per-type estimates are uncertain.
\item Type~B labels are ambiguous and partly reflect annotation gaps.
\item Clinical endpoints such as myocardial mass and apical wall thickness were not evaluated; how much the small false structures change them is left to future work.
\item The end-systolic apical rule of \Kt{} misses solid apical slices at end-diastole; one such slice was broken in one seed. Three seeds is the minimum for a robustness claim.
\end{itemize}

\section{Conclusion}
Applied to the whole short-axis stack, a uniform ring prior creates false myocardium on empty slices and false cavities in solid apical slices, which are most common in HCM, while Dice stays flat. The pattern holds across three training seeds. A two-rule selective prior avoids this without the expert mask. Topological priors should be slice-aware, and evaluated on the full stack with topology-aware metrics.

\section*{Code and data availability}
The ACDC dataset is publicly available from the challenge organisers \citep{bernard2018}. Code, analysis scripts and per-slice results are available at \url{https://github.com/EyupY2022/slice-aware-topological-priors}.

\section*{Acknowledgements}
This work was initiated during the author's visit to the University of Rochester. The author thanks M\"ujdat \c{C}etin (University of Rochester) for the early discussions on medical image analysis that shaped this study. ACDC data were provided by the organisers of the ACDC challenge \citep{bernard2018}.

\end{document}